\documentclass[11pt]{article}
\usepackage{yaonan}

\newcommand{\PriceofAnarchy}{\textsf{Price of Anarchy}}
\newcommand{\PoA}{\textsf{PoA}}
\newcommand{\OPT}{\mathsf{OPT}}
\newcommand{\FPA}{\mathsf{FPA}}
\newcommand{\loss}{\mathsf{loss}}

\title{The Price of Anarchy for First-Price Auctions:\\
A Short Proof of the $1 - 1/e^{2}$ Lower Bound}

\def\version{Full}

\ifthenelse{\equal{\version}{Full}}
{\author{Zhengbin Chen\thanks{Key Laboratory of Interdisciplinary Research of Computation and Economics, Shanghai University of Finance and Economics. Email: {\tt zbchen2005@gmail.com}}
\and
Yaonan Jin\thanks{Hong Kong University of Science and Technology. Email: {\tt jinyaonan@ust.hk}}
\and
Pinyan Lu\thanks{Key Laboratory of Interdisciplinary Research of Computation and Economics, Shanghai University of Finance and Economics. Email: {\tt lu.pinyan@mail.shufe.edu.cn}}
\and
Zhihao Gavin Tang\thanks{Key Laboratory of Interdisciplinary Research of Computation and Economics, Shanghai University of Finance and Economics. Email: {\tt tang.zhihao@mail.shufe.edu.cn}}}}
{\ifthenelse{\equal{\version}{Anonymous}}
{\author{Anonymous Submission}}{}}
\date{}

\begin{document}

\maketitle
\begin{abstract}
Jin and Lu (JACM'23) established that the \textsf{PoA} for first-price auctions is $1 - 1 / e^{2} \approx 0.8647$. This note presents a substantially shorter proof of the lower-bound part.
\end{abstract}

\section{Introduction}
\label{sec:intro}

In a first-price auction, $n \ge 1$ bidders compete for a single indivisible item \cite{V61}. Each bidder $i \in [n]$ draws an independent private value $v_{i} \ge 0$ from a public distribution/CDF $V_{i}$ and uses his/her (possibly randomized) independent strategy $s_{i}$ to determine a bid $b_{i} = s_{i}(v_{i}) \ge 0$. The highest bidder wins the item and pays his/her bid, while all other bidders pay zero.

Let $u_{i}(v, b)$ denote bidder $i$'s expected utility from bidding $b$ at value $v$, i.e., $(v - b)$ times the winning probability with bid $b$ against all other bidders. The standard solution concept is \textit{(mixed) Bayesian Nash equilibrium}: A strategy profile $\bs = \{s_{i}\}_{i \in [n]}$ constitutes such an equilibrium when
\[
    \E_{s_{i}}[u_{i}(v, s_{i}(v))] ~\ge~ u_{i}(v, b),
    \qquad \forall i \in [n],\ v \in \supp(V_{i}),\ b \ge 0.
\]

It is well known that the expected auction welfare $\FPA$ (the expected value of the winning bidder at an equilibrium) may fall short of the expected optimal welfare $\OPT$ (the expected highest value among all bidders) \cite{V61}. This motivates the study of the {\PriceofAnarchy} ({\PoA}) \cite{KP99}, the worst-case welfare guarantee over all first-price auctions and their equilibria:
\[
    \PoA ~\eqdef~
    \inf \biggl\{\frac{\FPA}{\OPT} \biggmid 0 < \OPT < +\infty\biggr\}.
\]

Following a series of works~\cite{ST13, S14, HHT14, HTW18}, the second and third authors derived the tight bound of $1 - 1 / e^{2} \approx 0.8647$~\cite{JL23poa} and extended the same bound to the \textsf{Price of Stability}~\cite{JL23pos}.

\begin{theorem}[{\cite[Theorem~1]{JL23poa}}]
\label{thm:poa}
The {\PoA} of first-price auctions is $1 - 1 / e^{2} \approx 0.8647$.
\end{theorem}

\noindent
The original lower-bound proof has two parts:
an equivalent reformulation of the {\PoA} problem in terms of equilibrium bid CDFs \cite[Section~2]{JL23poa}, and a characterization of worst-case instances through a sequence of reductions and a variational analysis~\cite[Sections~3--5]{JL23poa}. This note retains the structural results from the first part (\Cref{sec:prelim}) and replaces the second part with a substantially shorter proof (\Cref{sec:proof}).

\section{Preliminaries}
\label{sec:prelim}

Throughout, we write $\bv = (v_{i})_{i \in [n]}$, $\bb = (b_{i})_{i \in [n]}$, and $(x)_{+} \eqdef \max(x, 0)$ for $x \in \R$.
Given \textit{independent} value CDFs $\bV = \{V_{i}\}_{i \in [n]}$ and \textit{independent} equilibrium strategies $\bs = \{s_{i}\}_{i \in [n]}$, the associated \textit{independent} equilibrium bid CDFs $\bB = \{B_{i}\}_{i \in [n]}$ are also specified, i.e., each $B_{i}$ is the CDF of bid $b_{i} = s_{i}(v_{i})$, where $v_{i} \sim V_{i}$. Following~\cite[Section~2]{JL23poa}, we define the CDFs $\{B_{-i}\}_{i \in [n]}$ and $B$.
\begin{align*}
    B_{-i}(b) & ~\eqdef~
    \prod\nolimits_{j \ne i} B_{j}(b),
    \qquad \forall i \in [n],
    \tag{Competing Bid CDFs}\\
    B(b) & ~\eqdef~
    \prod\nolimits_{i \in [n]} B_{i}(b).
    \tag{First-Order Bid CDF}
\end{align*}
Let $\underline{b} \eqdef \inf(\supp(B))$ and $\bar{b} \eqdef \sup(\supp(B))$ be the support endpoints of $B$. We may assume $\underline{b} < \bar{b}$; otherwise, $\FPA = \OPT$ (\Cref{prop:boundary}). Define the bid-to-value mappings $\{\varphi_{i}\}_{i \in [n]}$ and $\varphi$ on $(\underline{b}, \bar{b})$.
\[\begin{aligned}
    \varphi_{i}(b)
    & ~\eqdef~ b + \frac{B_{-i}(b)}{B_{-i}'(b)},
    \qquad \forall i \in [n],\\
    \varphi(b)
    & ~\eqdef~ b + \frac{B(b)}{B'(b)}.
\end{aligned}\]
(Throughout, derivative formulas are understood almost everywhere, and we use right-continuous versions of the bid-to-value mappings.) Informally, each $\varphi_{i}$ is the inverse function of the corresponding $s_{i}$, and $\varphi$ is a surrogate for the $\varphi_{i}$'s.
We recall several structural results from~\cite[Section~2]{JL23poa}.

\begin{proposition}[{\cite[Lemma~2.7, Corollary~2.9, and Lemma~2.13]{JL23poa}}]
\label{prop:bid}
\leavevmode
\begin{enumerate}[leftmargin=*,nosep]
    \item The CDFs $\{B_{i}\}_{i \in [n]}$ are locally absolutely continuous on $(\underline{b}, +\infty)$.
    
    \item The CDFs $B$ and $\{B_{-i}\}_{i \in [n]}$ have positive derivatives almost everywhere on $(\underline{b}, \bar{b})$.
\end{enumerate}
\end{proposition}

\begin{proposition}[{\cite[Lemma~2.13 and Fact~B]{JL23poa}}]
\label{prop:mappings}
\leavevmode
\begin{enumerate}[leftmargin=*,nosep]
    \item The mapping $\varphi$ is weakly increasing on $(\underline{b}, \bar{b})$ and satisfies $b < \varphi(b) \le \min_{i \in [n]} \varphi_{i}(b)$, for every $b \in (\underline{b}, \bar{b})$.

    \item $\{b_{i} > \underline{b}\} \overset{\textnormal{a.s.}}{\implies} \{v_{i} = \varphi_{i}(b_{i})\}$, for every $i \in [n]$.
\end{enumerate}
\end{proposition}

\begin{proposition}[{\cite[Lemmas~2.11, 2.13, 2.16, and~2.19 and Corollary~2.14]{JL23poa}}]
\label{prop:boundary}
\leavevmode
\begin{enumerate}[leftmargin=*,nosep]
    \item The winner has the highest value, almost surely, whenever $\max(\bb) = \underline{b}$.

    \item $\{b_{i} \le b\} \overset{\textnormal{a.s.}}{\implies} \{v_{i} \le \varphi_{i}(b)\}$ and $\{b_{i} > b\} \overset{\textnormal{a.s.}}{\implies} \{v_{i} \ge \varphi_{i}(b)\}$ for every $i \in [n]$ and $b \in (\underline{b}, \bar{b})$.
\end{enumerate}
\end{proposition}

\section{Proof of the Lower Bound}
\label{sec:proof}
The proof follows from \Cref{lem:comparison,lem:integral}. 

\begin{lemma}
\label{lem:comparison}
The welfare loss satisfies $\OPT - \FPA \le \E_{\bv}[\loss(\max(\bv))]$, where
\[
    \loss(v) ~\eqdef~ \int_{\underline{b}}^{\bar{b}} B(b) \cdot \frac{(v - \varphi(b))_{+}}{\max(v, \varphi(b)) - b}\, \dd b
    ~\equiv~ \int_{\underline{b}}^{\bar{b}} \frac{B(b)}{1 + (\varphi(b) - b) / (v - \varphi(b))_{+}}\, \dd b.
\]
\end{lemma}

\begin{proof}
Welfare loss arises only from winning bids $b \in (\underline{b}, \bar{b})$ (\Cref{prop:bid,prop:boundary}). Bidder $i \in [n]$ wins at bid $b_{i} = b$ with density $B_{i}'(b) \cdot B_{-i}(b)$ and has value $v_{i} = \varphi_{i}(b)$ (\Cref{prop:bid,prop:mappings}); this amounts to conditioning the other bidders' values on $\{\max(\bb_{-i}) \le b\}$. By independence across bidders and the implication $\{b_{i} \le b\} \overset{\textnormal{a.s.}}{\implies} \{v_{i} \le \varphi_{i}(b)\}$ (\Cref{prop:boundary}), the conditional welfare loss can be written as $\E_{\bv, \bb} \bigl[(\max(\bv) - \varphi_{i}(b))_{+} \bigmid \max(\bb) \le b\bigr]$. Integrating over the winning bid $b \in (\underline{b}, \bar{b})$ gives
\[
    \OPT - \FPA
    ~=~ \int_{\underline{b}}^{\bar{b}} \E_{\bv, \bb}\biggl[
    \sum\nolimits_{i \in [n]} B_{i}'(b) \cdot B_{-i}(b) \cdot (\max(\bv) - \varphi_{i}(b))_{+} \biggmid \max(\bb) \le b\biggr]\, \dd b.
\]
For $b \in (\underline{b}, \bar{b})$, choose $i_{b} \in \argmax_{i \in [n]} \varphi_{i}(b)$. Combining facts $\{\max(\bb) \le b\} \overset{\textnormal{a.s.}}{\implies} \{\max(\bv) \le \varphi_{i_{b}}(b)\}$ (\Cref{prop:boundary}) and $b \le \varphi(b) \le \varphi_{i}(b),\ \forall i \in [n]$ (\Cref{prop:mappings}) gives
\[\begin{aligned}
    & \phantom{~=~} \sum\nolimits_{i \in [n]} B_{i}'(b) \cdot B_{-i}(b) \cdot (\max(\bv) - \varphi_{i}(b))_{+}\\
    & ~\le~ (\max(\bv) - \varphi(b))_{+} \cdot \biggl(\sum\nolimits_{i \ne i_{b}} B_{i}'(b) \cdot B_{-i}(b)\biggr)
    ~=~ (\max(\bv) - \varphi(b))_{+} \cdot \frac{B(b)}{\varphi_{i_{b}}(b) - b}\\
    & ~\le~ (\max(\bv) - \varphi(b))_{+} \cdot \frac{B(b)}{\max(\max(\bv), \varphi(b)) - b}
    ~=~ \frac{B(b)}{1 + (\varphi(b) - b) / (\max(\bv) - \varphi(b))_{+}}.
\end{aligned}\]
Plugging this into the above formula gives
\[\begin{aligned}
    \OPT - \FPA
    & ~\le~ \int_{\underline{b}}^{\bar{b}} \E_{\bv, \bb}\biggl[
    \frac{B(b)}{1 + (\varphi(b) - b) / (\max(\bv) - \varphi(b))_{+}} \biggmid \max(\bb) \le b\biggr]\, \dd b\\
    & ~\le~ \int_{\underline{b}}^{\bar{b}} \E_{\bv}\biggl[
    \frac{B(b)}{1 + (\varphi(b) - b) / (\max(\bv) - \varphi(b))_{+}}\biggr]\, \dd b\\
    & ~=~ \E_{\bv}[\loss(\max(\bv))].
\end{aligned}\]
The second inequality stochastically enlarges $\max(\bv)$, since conditioning on $\{b_{i} \le b\}$ truncates $v_{i} \sim V_{i}$ from above (\Cref{prop:boundary}); note that the integrand is weakly increasing in $\max(\bv)$.
\end{proof}

\begin{lemma}
\label{lem:integral}
The function $\loss(v)$ in \Cref{lem:comparison} satisfies $\loss(v) \le e^{-2} \cdot v$ for every $v \ge 0$.
\end{lemma}

\begin{proof}
Define the potential function
\[
    \Phi(y) ~\eqdef~
    \begin{cases}
        e^{-2}, & y \in [0, e^{-2}),\\
        \dfrac{y \ln(1 / y)}{4 - \ln(1 / y)}, & y \in [e^{-2}, 1].
    \end{cases}
\]
It is easy to check that $0 \le \Phi(y) \le e^{-2}$, $\Phi'(y) \le 0$, and $y \le \Phi(y) + 2y \cdot \sqrt{-\Phi'(y)}$ for $y \in [0, 1]$.\footnote{When $y \in [e^{-2}, 1]$, we have $\Phi'(y) = -\frac{(2 - \ln(1 / y))^{2}}{(4 - \ln(1 / y))^{2}}$, which implies $\Phi(y) \le \Phi(e^{-2}) = e^{-2}$ and $\Phi(y) + 2y \cdot \sqrt{-\Phi'(y)} = y$.}

The case of $\loss(v) = 0$ is immediate. Otherwise, the bids $b \in (\underline{b}, \bar{b})$ with $v > \varphi(b)$ form a nonempty interval $(\underline{b}, \varphi^{-1}(v)) \subseteq (\underline{b}, \bar{b})$, since $\varphi$ is weakly increasing (\Cref{prop:mappings}). Almost every bid $b \in (\underline{b}, \varphi^{-1}(v))$ satisfies $v > \varphi(b) \ge b > \underline{b}$ and $B'(b) > 0$ (\Cref{prop:bid,prop:mappings}), so it follows that
\[\begin{aligned}
    B(b) \cdot \frac{v - \varphi(b)}{v - b}
    & ~=~ B(b) - \frac{(B(b))^{2}}{(v - b) \cdot B'(b)}\\
    \mr{$y \le \Phi(y) + 2y \sqrt{-\Phi'(y)}$}
    & ~\le~ \Phi(B(b)) + 2B(b) \cdot \sqrt{-\Phi'(B(b))}-\frac{(B(b))^{2}}{(v - b) \cdot B'(b)}\\
    \mr{AM--GM inequality}
    & ~\le~ \Phi(B(b)) + (-\Phi'(B(b))) \cdot (v - b) \cdot B'(b)\\
    & ~=~ \frac{\dd}{\dd b}\bigl[-(v - b) \cdot \Phi(B(b))\bigr].
\end{aligned}\]
Integrating over this interval and dropping the term associated with $\varphi^{-1}(v)$ (which is nonpositive) yields
\[
    \loss(v)
    ~\le~ \int_{\underline{b}}^{\varphi^{-1}(v)} \dd \bigl[-(v - b) \cdot \Phi(B(b))\bigr]
    ~\le~ (v - \underline{b}) \cdot \Phi(B(\underline{b}))
    ~\le~ e^{-2} \cdot v.
    \qedhere
\]
\end{proof}

\noindent
Combining \Cref{lem:comparison,lem:integral} immediately establishes the lower-bound part of \Cref{thm:poa}:
\[
    \OPT - \FPA
    ~\le~ \E_{\bv}[\loss(\max(\bv))]
    ~\le~ e^{-2} \cdot \OPT
    \qquad\implies\qquad
    \FPA ~\ge~ (1 - 1 / e^{2}) \cdot \OPT.
\]


\paragraph{AI Disclosure.}
ChatGPT 6 Astra discovered this proof, and the authors take full responsibility for all content.

\begin{flushleft}
\bibliographystyle{alphaurl}
\bibliography{main}

@article{V61,
  author  = {William Vickrey},
  title   = {Counterspeculation, auctions, and competitive sealed tenders},
  journal = {The Journal of Finance},
  volume  = {16},
  number  = {1},
  pages   = {8--37},
  year    = {1961},
  doi     = {10.1111/j.1540-6261.1961.tb02789.x}
}

@inproceedings{KP99,
  author    = {Elias Koutsoupias and Christos H. Papadimitriou},
  title     = {Worst-case equilibria},
  booktitle = {Proceedings of the 16th Annual Symposium on Theoretical Aspects of Computer Science ({STACS})},
  series    = {Lecture Notes in Computer Science},
  volume    = {1563},
  pages     = {404--413},
  publisher = {Springer},
  year      = {1999},
  doi       = {10.1007/3-540-49116-3_38}
}

@inproceedings{ST13,
  author    = {Vasilis Syrgkanis and {\'E}va Tardos},
  title     = {Composable and efficient mechanisms},
  booktitle = {Proceedings of the 45th Annual {ACM} Symposium on Theory of Computing ({STOC})},
  pages     = {211--220},
  publisher = {ACM},
  year      = {2013},
  doi       = {10.1145/2488608.2488635}
}

@inproceedings{HTW18,
  author    = {Darrell Hoy and Samuel Taggart and Zihe Wang},
  title     = {A tighter welfare guarantee for first-price auctions},
  booktitle = {Proceedings of the 50th Annual {ACM} {SIGACT} Symposium on Theory of Computing ({STOC})},
  pages     = {132--137},
  publisher = {ACM},
  year      = {2018},
  doi       = {10.1145/3188745.3188944}
}

@inproceedings{HHT14,
  author    = {Jason D. Hartline and Darrell Hoy and Sam Taggart},
  title     = {Price of anarchy for auction revenue},
  booktitle = {Proceedings of the 15th {ACM} Conference on Economics and Computation ({EC})},
  pages     = {693--710},
  publisher = {ACM},
  year      = {2014},
  doi       = {10.1145/2600057.2602878}
}

@phdthesis{S14,
  author = {Vasileios Syrgkanis},
  title  = {Efficiency of mechanisms in complex markets},
  school = {Cornell University},
  year   = {2014}
}

@article{JL23poa,
  author  = {Yaonan Jin and Pinyan Lu},
  title   = {First price auction is {$1-1/e^{2}$} efficient},
  journal = {Journal of the ACM},
  volume  = {70},
  number  = {5},
  pages   = {36:1--36:86},
  year    = {2023},
  doi     = {10.1145/3617902}
}

@inproceedings{JL23pos,
  author    = {Yaonan Jin and Pinyan Lu},
  title     = {The price of stability for first price auction},
  booktitle = {Proceedings of the 2023 {ACM-SIAM} Symposium on Discrete Algorithms ({SODA})},
  pages     = {332--352},
  publisher = {SIAM},
  year      = {2023},
  doi       = {10.1137/1.9781611977554.ch14}
}
\end{flushleft}

\end{document}